\documentclass[11pt]{article}
\usepackage{authblk}

\usepackage{authblk} 

\usepackage[T1]{fontenc}
\usepackage{lmodern}
\usepackage{amsmath}
\usepackage{amssymb}
\usepackage{amsthm}
\usepackage{mathtools}
\usepackage{graphicx}
\usepackage{booktabs}
\usepackage{algorithm}
\usepackage{algpseudocode}
\usepackage{xcolor}
\usepackage[disable]{todonotes}
\usepackage[colorlinks=true,linkcolor=blue,citecolor=blue,urlcolor=blue]{hyperref}
\usepackage{caption}

\newcommand{\ind}{\mathbf{1}}
\newcommand{\E}{\mathbb{E}}
\newcommand{\Q}{\mathbb{Q}}
\newcommand{\R}{\mathbb{R}}
\newcommand{\Ecap}{E_{\mathrm{cap}}}
\newcommand{\Lop}{\mathcal{L}}
\newcommand{\Loss}{\mathcal{J}}
\newcommand{\diff}{\mathrm{d}}

\allowdisplaybreaks

\usepackage[top=2.8cm,bottom=2.8cm,left=2.5cm,right=2.5cm]{geometry}

\newtheorem{proposition}{Proposition}

\newtheorem{remark}{Remark}

\title{AFPA: Alternating FBSDE--PINN Algorithm for Structural \\ Carbon Allowance Pricing}

\author{Erwan Chartier\footnote{ \href{mailto:chartier@uni-wuppertal.de}{chartier@uni-wuppertal.de}} ,
Matthias Ehrhardt\footnote{ \href{mailto:ehrhardt@uni-wuppertal.de}{ehrhardt@uni-wuppertal.de}} 
}

\affil{University of Wuppertal, Chair of Applied and Computational Mathematics,\\
Gaußstrasse 20, 42119 Wuppertal, Germany}

\begin{document}
\maketitle

\begin{tikzpicture}[remember picture,overlay]
	\node[anchor=north east,inner sep=20pt] at (current page.north east)
	{\includegraphics[scale=0.2]{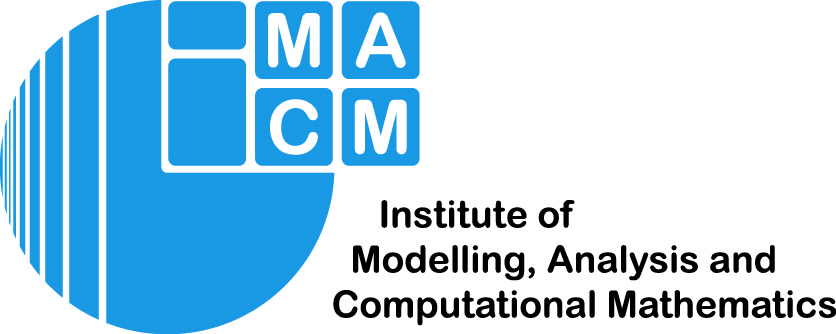}};
\end{tikzpicture}

\begin{abstract}
Structural models of emission trading systems determine the price of a carbon allowance based on market fundamentals, such as electricity demand, fuel prices, and cumulative emissions.
Because the emission rate depends on the allowance price via the merit order of power generation, the allowance price is the solution to a fully coupled forward--backward stochastic differential equation (FBSDE).
Equivalently, it solves a nonlinear, degenerate parabolic partial differential equation (PDE) in several state variables with a discontinuous terminal condition.
Grid-based solvers suffer from the curse of dimensionality, and standard physics-informed neural networks (PINNs) tend to overshoot and undershoot near the terminal discontinuity.
We propose an Alternating FBSDE--PINN Algorithm (AFPA) that uses two representations of the same pricing problem.
The PINN enforces the local differential form of the PDE, and a deep FBSDE solver simulated by Monte Carlo provides pathwise estimates based on the probabilistic representation.
These two neural networks are alternately trained and coupled through mutual consistency terms.
In particular, the Monte Carlo estimates enter the PINN loss as a probabilistic consistency regularization, and we show that Monte Carlo noise in these estimates does not bias the minimizer of the expected regularization term.
Collocation points concentrated near the discontinuity and an exact boundary condition at the emission cap complete the method.
Numerical experiments on fully coupled benchmark FBSDEs with known solutions show that the Monte Carlo supervision reduces the PINN error at the initial state and along the trajectories by a factor of up to five, and that each coupling direction improves the receiving network when the emitting network is the more accurate one.
\end{abstract}

\begin{minipage}{0.9\linewidth}
 \footnotesize
\textbf{AMS classification:} 	65M75,  65C05, 68T07, 91G60, 60H35

\medskip

\noindent
\textbf{Keywords:} 
Physics-informed neural networks, Monte Carlo methods, Forward--backward stochastic differential equations, Carbon emission markets
\end{minipage}

%%%%%%%%%%%%%%%%%%%%%%%%%%%%%%%% Intro
\section{Introduction}\label{sec:intro}
The decarbonization of energy systems has made carbon emission markets central to environmental and industrial policy.
Cap-and-trade programs, like the \textit{European Union Emissions Trading System} (EU ETS), place an economic value on greenhouse gas emissions by issuing tradable emission allowances.
Since allowance prices impact production costs, power plant dispatch, fuel switching, and investment decisions, market participants, system operators, and regulators require reliable quantitative models to evaluate market scenarios and regulatory interventions.
From an industrial mathematics perspective, this requires computational methods that integrate stochastic modeling, numerical simulation, and data-driven techniques to create efficient decision support tools.

Early models of emission allowances directly prescribed the price dynamics via a stochastic process. This permits the use of classical derivative pricing techniques, but it ignores price formation mechanisms.
In contrast, equilibrium and structural models explicitly link the allowance price to the underlying market, see e.g., Carmona and Hinz~\cite{Carmona11} and Chesney and Taschini~\cite{Chesney12}.
In Howison and Schwarz's structural risk-neutral framework \cite{Howison12,Howison15,Schwarz12}, the allowance price is determined by electricity demand, cumulative emissions, and fuel-dependent generation costs.
Since the emission rate depends on the allowance price through merit-order dispatch, this leads to a fully coupled \textit{forward--backward stochastic differential equation} (FBSDE),
whose decoupling field satisfies a nonlinear parabolic \textit{partial differential equation} (PDE).
The mathematical analysis of these equations is challenging: the forward equation for cumulative emissions is degenerate and the terminal condition is discontinuous.
Carmona et al.~\cite{Carmona13b} and Carmona and Delarue~\cite{Carmona13c} showed that such singular FBSDEs are well-posed only after relaxing the terminal condition.
Chassagneux, Chotai, and Crisan~\cite{Chassagneux23,Chotai19} extended the theory to multi-period markets with banking and borrowing.

Numerically solving these pricing problems remains challenging.
As the number of stochastic factors increases, finite difference methods~\cite{Baamonde21,Hendricks14}, finite element methods~\cite{Baamonde23a,Baamonde23b}, sparse grid methods~\cite{Clevenhaus21,HendricksDiss,Munoz26}, and tree-based methods~\cite{Chassagneux25} become prohibitively expensive.
Radial basis function methods~\cite{Pettersson08} and regression-based Monte Carlo schemes~\cite{Bouchard04} alleviate some of these difficulties.
Deep learning methods for BSDEs~\cite{E17,Han18} and coupled FBSDEs~\cite{Andersson26,Ji20} scale to high dimensions.
For singular FBSDEs arising in carbon markets, Chassagneux and Yang~\cite{Chassagneux22} combined neural network regression with conservative finite difference schemes.
However, these methods primarily approximate the price along simulated paths or at a fixed initial state, whereas scenario analysis requires a global approximation of the pricing function on the entire state space.

\textit{Physics-informed neural networks} (PINNs)~\cite{PINN} provide such a global, mesh-free approximation by minimizing the residual of the PDE together with the terminal and boundary conditions, see~\cite{Blechschmidt21,PINNPIKAN} for reviews.
However, standard PINNs perform poorly for problems with discontinuous data.
Due to the spectral bias of neural networks~\cite{Tancik20}, high-frequency components of the solution are learned slowly.
This leads to slow convergence and over- and undershooting near the discontinuity~\cite{Khodakarami26,Wang21}.
Fourier feature embeddings~\cite{Batuwatta26,Tancik20,Wang21} and reparameterized architectures~\cite{YWang26} mitigate this effect but do not eliminate it.

In this work, we propose an \textit{Alternating FBSDE--PINN Algorithm} (AFPA), which uses two equivalent yet computationally distinct representations of the pricing problem.
A PINN enforces the local differential form of the pricing PDE, whereas a deep FBSDE solver, inspired by Ji et al.~\cite{Ji20} and simulated by Monte Carlo, approximates the probabilistic representation along paths.
The two networks are alternately trained and coupled through consistency terms.
The Monte Carlo estimates enter the PINN loss as \textit{probabilistic consistency regularization} based on the nonlinear Feynman--Kac formula~\cite{Pardoux92} (see~\cite{Ma94} for the fully coupled case).
They act as interior anchor values in regions of low regularity but do not replace the PDE constraint.
This method can be viewed as a multi-fidelity approach~\cite{Penwarden22}, wherein the noisy Monte Carlo estimates provide global, low-fidelity information, and the PDE residual provides the high-fidelity, local constraint.
Unlike data-assisted PINNs~\cite{PINN}, the additional data are not measurements, but rather are generated from the stochastic representation of the same model.
Note that the term ``Monte Carlo PINN'' has recently been used in a different sense: for PINNs in which Monte Carlo sampling approximates integral operators inside the PDE residual~\cite{Jan26,Lin25}.
Here, Monte Carlo simulation provides values of the solution itself.

The idea closest to ours is due to Tepakbong et al.~\cite{Tepakbong26}, who recently augmented the PINN loss with pointwise labels obtained from Monte Carlo averages of the \emph{Feynman--Kac functional} (FK-PINNs) in work independent of ours.
For linear, second-order PDEs, they demonstrated that this sparse supervision behaves as an operator-level preconditioner for the PINN loss and derived non-asymptotic error bounds.
They also noted that the nonlinear Feynman--Kac formula suggests extending this approach to semilinear problems by coupling PINNs with Monte Carlo BSDE solvers~\cite[Appendix~A.3]{Tepakbong26}.
This paper develops such a coupling for a fully coupled, degenerate, nonlinear problem with a discontinuous terminal condition.
In this setting, Monte Carlo labels cannot be generated independently of the unknown solution because simulating emissions requires the allowance price itself.
This is why we couple a PINN with a deep FBSDE solver and alternately train both networks.

This paper makes four contributions.
First, we propose AFPA, a hybrid Monte Carlo--PINN approach for the nonlinear pricing PDEs of structural carbon market models, which couples a PINN with a deep FBSDE solver through mutual consistency terms.
Second, we extend the Feynman--Kac supervision of PINNs~\cite{Tepakbong26} from linear PDEs to this fully coupled setting via a probabilistic consistency regularization.
We show that, for exactly coupled paths, the Monte Carlo noise merely adds a constant to the expected loss and therefore does not bias its minimizer.
Third, we tailor the method to the carbon pricing problem by concentrating collocation points near the terminal discontinuity and by exploiting an exact boundary condition at the emission cap.
Fourth, we study both coupling directions systematically on fully coupled benchmark FBSDEs with known solutions.
The experiments show that each coupling improves the receiving network when the emitting network is the more accurate one, and that it transmits the bias of the emitting network otherwise.

The remainder of this paper is organized as follows.
Section~\ref{sec:model} introduces the structural carbon market model and the associated pricing PDE.
Section~\ref{sec:method} presents the AFPA method.
Section~\ref{sec:numerics} reports numerical experiments on benchmark problems, and Section~\ref{sec:conclusion} concludes the paper.

%%%%%%%%%%%%%%%%%
\section{Structural Carbon Market Model and Pricing Equation}\label{sec:model}

\subsection{Emission Trading}\label{sec:ets}
In a cap-and-trade system, the regulator sets a cap $\Ecap$ on total emissions during a compliance period $[0, T]$.
Then, the regulator issues a corresponding number of allowances.
Each allowance entitles its holder to emit one unit of carbon dioxide equivalent.
At the end of the period, every regulated firm must surrender one allowance for each unit emitted or pay a penalty $\Pi$ for each uncovered unit.
Consequently, allowances are worthless at time $T$ if the cumulative emissions $E_T$ remain below the cap.
Otherwise, each allowance is worth the penalty $\Pi$.
The EU ETS adds further mechanisms, such as banking and borrowing between periods and the Market Stability Reserve (MSR).
Since this paper focuses on a numerical method, we restrict ourselves to Howison and Schwarz's single-period model~\cite{Howison12,Howison15}, which captures the essential interaction between electricity generation, emissions, and allowance prices.

\subsection{The Structural Model}\label{sec:structural}
In structural models, emissions do not result from an exogenous stochastic process, but rather from electricity generation.
Power plants are dispatched in increasing order of their marginal costs (merit order) until demand is met.
Marginal costs depend on fuel prices, plant efficiencies, and the allowance price, since carbon-intensive plants must cover their emissions.
Thus, the allowance price affects the merit order and, consequently, the emission rate. Meanwhile, the cumulative emissions determine the terminal value of the allowance.

Let $\bigl(\Omega,\mathcal{F},(\mathcal{F}_t)_{t\in[0,T]},\Q\bigr)$ be a filtered probability space, where $\Q$ denotes a risk-neutral measure, and let $r\ge 0$ be the constant risk-free interest rate.
We denote by $D_t$ the electricity demand, by $E_t$ the cumulative emissions, by $P_t=\bigl(P_t^{(1)},\ldots,P_t^{(m)}\bigr)$ the prices of $m$ fuels, and by $A_t$ the allowance price.
The state vector is $X_t=(D_t,E_t,P_t) \in \R^n$ with $n=m+2$.
Under $\Q$, we consider the \textit{forward--backward system}
\begin{subequations}\label{eq:fbsde}
\begin{align}
  \diff D_t &= \mu_D(t,D_t)\,\diff t + \sigma_D(t,D_t)\,\diff W_t^D, \label{eq:fbsde_D}\\
   \diff E_t &= \mu_E(t,D_t,E_t,P_t,A_t)\,\diff t,  \label{eq:fbsde_E}\\
   \diff P_t^{(i)} &= \mu_i(t,P_t^{(i)})\,\diff t
    + \sigma_i(t,P_t^{(i)})\,\diff W_t^{(i)}, \qquad i=1,\ldots,m, \label{eq:fbsde_P}\\
   \diff A_t &= rA_t\,\diff t + Z_t^D\,\diff W_t^D + \sum_{i=1}^m Z_t^{(i)}\,\diff W_t^{(i)},
     \qquad A_T = g(E_T), \label{eq:fbsde_A}
\end{align}
\end{subequations}
with the \textit{terminal payoff}
\begin{equation}\label{eq:payoff}
    g(e) = \Pi\,\ind_{\{e\ge \Ecap\}}.
\end{equation}
Here, $W^D,W^{(1)},\ldots,W^{(m)}$ are Brownian motions such that
$W^D$ is independent of the fuel noise, and for $i,j=1,\dots,m$ the
correlations are given by $\diff\langle W^{(i)},W^{(j)}\rangle_t = \rho_{ij}\,\diff t$ with $\rho_{ii}=1$.
The emission rate $\mu_E\ge 0$ is determined by the merit order.
It increases with demand and decreases with the allowance price, because a higher allowance price shifts generation toward less carbon-intensive plants.
The dependence of $\mu_E$ on $A_t$ couples the forward equations to the backward equation~\eqref{eq:fbsde_A}.
Therefore, \eqref{eq:fbsde} is a fully coupled FBSDE.
The process $(Z^D,Z^{(1)},\ldots,Z^{(m)})$ is part of the solution and determines the martingale part of the allowance price.
Since the discounted allowance price $\mathrm{e}^{-rt}A_t$ is a $\Q$-martingale,
\begin{equation}\label{eq:price}
    A_t = \E^{\Q}\bigl[ \mathrm{e}^{-r(T-t)}\,g(E_T)\,\big|\,\mathcal{F}_t \bigr],
    \qquad t\in[0,T].
\end{equation}
Note that $E_T$ in~\eqref{eq:price} depends on the entire path of $A$,
so \eqref{eq:price} is an implicit (fixed-point) characterization of the price rather than an explicit formula.

\subsection{The Pricing PDE}\label{sec:pde}
We look for the allowance price in the form $A_t=u(t,X_t)$ with a deterministic pricing function (decoupling field) $u\colon[0,T]\times\R^n \to\R$, as discussed by Ma, Protter, and Yong~\cite{Ma94}.
Assume for the moment that $u$ is of class $C^{1,2}$ (which
does not hold at the terminal time $T$).
Applying It\^o's formula to $u(t,X_t)$ and comparing the drift with \eqref{eq:fbsde_A} yields, with $x=(D,E,P)$, the PDE
\begin{equation}\label{eq:pde}
   \partial_t u + \Lop u + \mu_E(t,D,E,P,u)\,\partial_E u - r u = 0,
     \qquad (t,x)\in[0,T)\times\R^n,
\end{equation}
where $\Lop$ denotes the generator of the uncoupled diffusion part,
\begin{equation}\label{eq:generator}
   \Lop u = \mu_D\,\partial_D u + \frac{1}{2}\,\sigma_D^2\,\partial_{DD} u
   + \sum_{i=1}^m  \mu_i\,\partial_{P_i} u
    + \frac{1}{2}\sum_{i,j=1}^m \rho_{ij}\,\sigma_i\sigma_j\, \partial_{P_iP_j} u,
\end{equation}
together with the terminal condition
\begin{equation}\label{eq:terminal}
    u(T,x) = g(E) = \Pi\,\ind_{\{E\ge\Ecap\}}.
\end{equation}
Comparing the martingale parts gives
\begin{equation*}
   Z_t^D = \sigma_D\,\partial_D u(t,X_t), \qquad
    Z_t^{(i)} = \sigma_i\,\partial_{P_i} u(t,X_t),  \quad i=1,\ldots,m.
\end{equation*}

There are two features that make equations \eqref{eq:pde}--\eqref{eq:terminal} difficult to solve numerically.
First, the equation is nonlinear, because the coefficient of $\partial_E u$ depends on the solution itself.
Since there is no diffusion in the $E$-direction, $\partial_E u$ is the highest-order derivative in this direction.
Thus, the pricing equation \eqref{eq:pde} is a degenerate quasilinear parabolic PDE that behaves like a nonlinear scalar conservation law in~$E$ \cite{Carmona13c,Chassagneux22}.
Second, the terminal condition~\eqref{eq:terminal} is discontinuous at $E=\Ecap$, producing steep gradients of $u$ near $(t,E)=(T,\Ecap)$.

Three elementary properties of the solution are used below.
Since $0\le g\le\Pi$, the representation~\eqref{eq:price} gives
\begin{equation}\label{eq:bounds}
     0\le u(t,x)\le \Pi\,\mathrm{e}^{-r(T-t)}.
\end{equation}
Furthermore, since $\mu_E\ge 0$, the cumulative emissions are nondecreasing.
Once the cap has been reached, the penalty is due with certainty and, therefore,
\begin{equation}\label{eq:bc_cap}
      u(t,x) = \Pi\,\mathrm{e}^{-r(T-t)}
      \qquad\text{for all } E\ge\Ecap,\ t\in[0,T].
\end{equation}
Hence, it suffices to solve
\eqref{eq:pde} for $E<\Ecap$, with the exact Dirichlet condition~\eqref{eq:bc_cap} at $E=\Ecap$.
In this formulation, the discontinuity is located at the corner $(t,E)=(T,\Ecap)$, where the terminal value $0$ meets the boundary value $\Pi$.
Finally, the price is expected to be nondecreasing in $E$, since higher cumulative emissions make it more likely that the cap will be exceeded.

\begin{remark}[Singular Terminal Condition]\label{rem:singular}
Carmona et al.~\cite{Carmona13b} showed that, for fully coupled models of the form~\eqref{eq:fbsde}, the terminal condition $A_T=g(E_T)$ cannot, in general, be imposed pathwise.
Under suitable monotonicity assumptions on the emission rate, the FBSDE is well-posed only if the terminal condition is relaxed to
\begin{equation*}
    \Pi\,\ind_{\{E_T>\Ecap\}}\le A_T\le \Pi\,\ind_{\{E_T\ge\Ecap\}},
\end{equation*}
and the event $\{E_T=\Ecap\}$ may have positive probability.
For the numerical method, this means that the behavior of the solution near $(T,\Ecap)$ is genuinely singular and is not an artifact of the discretization.
\end{remark}

The same structure arises in multi-period models with banking and borrowing~\cite{Chassagneux23}, which lead to systems of higher dimension with more intricate coupling conditions.
Since the method proposed below is mesh-free, it can in principle be applied to these models without fundamental modifications.

\section{The AFPA Method}\label{sec:method}
The AFPA method uses two neural networks to solve the same pricing problem in two different ways:
a PINN $u_\theta$ for the PDE~\eqref{eq:pde}--\eqref{eq:terminal} (Section~\ref{sec:pinn}) and a deep FBSDE solver for the system~\eqref{eq:fbsde} (Section~\ref{sec:fbsde}).
Section~\ref{sec:pc} describes the coupling of both networks through probabilistic consistency terms.
Finally, the complete algorithm is presented in Section~\ref{sec:algorithm}.

%%%%%%%%%%%%%%%%%%%%%%%%5
\subsection{The Physics-Informed Neural Network}\label{sec:pinn}
We confine the state space to the bounded domain
\begin{equation*}
   \mathcal{D} = \bigl[D_{\min},D_{\max}\bigr] \times \bigl[E_{\min},\Ecap\bigr]
   \times \prod_{i=1}^m \bigl[ P_{\min}^{(i)},P_{\max}^{(i)} \bigr],
\end{equation*}
and rescale all inputs $(t,x)$ affinely to $[0,1]^{n+1}$.
The pricing function is approxi\-mated by a fully connected feedforward network $u_\theta(t,x)$ with parameters $\theta$.
All derivatives in the \textit{residual}
\begin{equation}\label{eq:residual}
  \mathcal{R}[u_\theta](t,x) = \partial_t u_\theta + \Lop u_\theta
  + \mu_E(t,D,E,P,u_\theta)\,\partial_E u_\theta - r u_\theta
\end{equation}
are computed by automatic differentiation.
Given sets of interior collocation points $\bigl\{(t_k,x_k)\bigr\}_{k=1}^{N_{\mathrm{r}}}\subset [0,T)\times\mathcal{D}$,
terminal points $\bigl\{x_k^{T}\bigr\}_{k=1}^{N_{\mathrm{T}}}\subset\mathcal{D}$,
and boundary points $\bigl\{(t_k^{\mathrm{b}},x_k^{\mathrm{b}})\bigr\}_{k=1}^{N_{\mathrm{b}}}$ on the face $E=\Ecap$, we define the \textit{loss terms}
\begin{align}
\Loss_{\mathrm{PDE}}(\theta) &= \frac{1}{N_{\mathrm{r}}}
  \sum_{k=1}^{N_{\mathrm{r}}} \bigl| \mathcal{R}[u_\theta](t_k,x_k) \bigr|^2,
  \label{eq:loss_pde}\\
\Loss_{\mathrm{TC}}(\theta) &= \frac{1}{N_{\mathrm{T}}}
  \sum_{k=1}^{N_{\mathrm{T}}} \bigl| u_\theta(T,x_k^{T})-g(x_k^{T}) \bigr|^2,
  \label{eq:loss_tc}\\
\Loss_{\mathrm{BC}}(\theta) &= \frac{1}{N_{\mathrm{b}}}
  \sum_{k=1}^{N_{\mathrm{b}}} \bigl| u_\theta(t_k^{\mathrm{b}},x_k^{\mathrm{b}})
  -\Pi\,\mathrm{e}^{-r(T-t_k^{\mathrm{b}})} \bigr|^2.
  \label{eq:loss_bc}
\end{align}
Here, with a slight abuse of notation, $g(x)=g(E)$ for $x=(D,E,P)$, and $\Loss_{\mathrm{BC}}$ enforces the exact boundary condition~\eqref{eq:bc_cap}, which encodes the monotonicity of the cumulative emissions.
No boundary conditions are imposed on the remaining faces of the truncated domain $\mathcal{D}$.

\subsection{The Deep FBSDE Solver}\label{sec:fbsde}
The stochastic component follows the deep FBSDE approach of Ji et al.~\cite{Ji20}.
Let $0=t_0<t_1<\dots<t_N=T$ be a uniform time grid with step size $\Delta t=T/N$,
and let $\Delta W_k$ denote the Brownian increments of $(W^D,W^{(1)},\ldots,W^{(m)})$.
A neural network $Z_\eta(t,x)$ with parameters $\eta$ approximates the martingale integrand.
The initial price $\widehat{A}_0$ is a trainable quantity.
For $J$ independent paths starting from initial states $\widehat{X}_0^{(j)}$, the \textit{Euler--Maruyama scheme} reads
\begin{equation}\label{eq:euler}
\begin{aligned}
\widehat{X}_{k+1}^{(j)} &= \widehat{X}_k^{(j)}
  + b\bigl( t_k,\widehat{X}_k^{(j)},\widehat{A}_k^{(j)} \bigr)\,\Delta t
  + \Sigma\bigl(t_k,\widehat{X}_k^{(j)}\bigr)\,\Delta W_k^{(j)},\\
\widehat{A}_{k+1}^{(j)} &= \widehat{A}_k^{(j)}
  + r\widehat{A}_k^{(j)}\,\Delta t
  + Z_\eta\bigl(t_k,\widehat{X}_k^{(j)} \bigr)\,\Delta W_k^{(j)},
\end{aligned}
\end{equation}
for $k=0,\ldots,N-1$, where $b$ and $\Sigma$ collect the drift and diffusion coefficients of~\eqref{eq:fbsde_D}--\eqref{eq:fbsde_P}.
Note that the drift of the estimator of the cumulative emissions $\widehat{E}$ depends on the current price estimate $\widehat{A}_k$, so the coupling is preserved in the simulation.
During the initial training phase, the parameters are determined by minimizing the \textit{terminal mismatch} at $t_N=T$ of the deep FBSDE solver:
\begin{equation}\label{eq:loss_fb0}
   \Loss_{\mathrm{FB}}^{(0)}(\eta) = \frac{1}{J}\sum_{j=1}^{J}
  \bigl| \widehat{A}_N^{(j)} - g \bigl(\widehat{E}_N^{(j)}\bigr) \bigr|^2.
\end{equation}
In later phases, the deep FBSDE solver is pulled closer to the current PINN approximation,
\begin{equation}\label{eq:loss_fb}
  \Loss_{\mathrm{FB}}(\eta;\theta) = \Loss_{\mathrm{FB}}^{(0)}(\eta)
  + \lambda_{\mathrm{C}}\,\frac{1}{J} \sum_{j=1}^{J}\sum_{k=0}^{N-1}
  \bigl| \widehat{A}_k^{(j)} - u_\theta \bigl(t_k,\widehat{X}_k^{(j)}\bigr) \bigr|^2 \,\Delta t,
\end{equation}
with a weight $\lambda_{\mathrm{C}}>0$ and fixed parameters $\theta$.

In contrast to the original deep BSDE method~\cite{Han18}, which trains a separate network at each time step, we use a single network that takes the time $t$ as an additional input, see~\cite{ChanWaiNam2019} for a detailed discussion of this choice.
This allows $Z_\eta$ to be evaluated at any time $t\in[0,T]$, not only on the time grid used for training.

\subsection{Probabilistic Consistency Regularization}\label{sec:pc}
The PDE residual~\eqref{eq:loss_pde} is a local constraint that provides only indirect information about the solution's values.
During training, many networks have similar residuals, yet differ considerably in regions of low regularity.
This results in slow convergence and in over- and undershooting near $(T,\Ecap)$.
To incorporate global information, we use the probabilistic representation~\eqref{eq:price}.

After each training phase of the deep FBSDE solver, we simulate $M$ new paths with~\eqref{eq:euler} and collect the data set
\begin{equation*}
     \mathcal{S} = \bigl\{ \bigl( t_k,\widehat{X}_k^{(j)},Y_k^{(j)} \bigr):
      j=1,\ldots,M,\ k\in\mathcal{K} \bigr\},
\end{equation*}
where $\mathcal{K}\subset\{0,\ldots,N-1\}$ is a set of sampling times and $Y_k^{(j)}$ is a target value for $u(t_k,\widehat{X}_k^{(j)})$.
The probabilistic consistency loss is given by
\begin{equation}\label{eq:loss_pc}
   \Loss_{\mathrm{PC}}(\theta) = \frac{1}{M\,|\mathcal{K}|} \sum_{j=1}^M \sum_{k\in\mathcal{K}}
   \bigl| u_\theta \bigl( t_k,\widehat{X}_k^{(j)} \bigr) - Y_k^{(j)} \bigr|^2.
\end{equation}
Two natural choices for the targets are:
\begin{equation}\label{eq:targets}
  \text{(a)}\quad Y_k^{(j)} = \widehat{A}_k^{(j)}, \qquad\qquad
  \text{(b)}\quad Y_k^{(j)} = \mathrm{e}^{-r(T-t_k)}\,
  g\bigl(\widehat{E}_N^{(j)}\bigr).
\end{equation}
Choice~(a) uses the price estimated by the deep FBSDE solver along the path.
It has a small variance, but it inherits the training error of the solver.
Choice~(b) is the discounted pathwise payoff, which is the classical Monte Carlo estimator of~\eqref{eq:price}.
The following result shows that choice~(b) is unbiased for exactly coupled paths.
Its variance, however, is large near the cap.
In our experiments, we use choice~(a).
For a linear PDE, that is, if $\mu_E$ does not depend on $A$, the paths can be simulated without knowing the solution.
In this case, choice~(b) reduces to the Feynman--Kac labels of FK-PINNs~\cite{Tepakbong26}.

\begin{proposition}[Unbiasedness of the Probabilistic Consistency Loss]\label{prop:pc}
Assume that the FBSDE~\eqref{eq:fbsde} has a solution $(X,A,Z)$ with $A_t=u(t,X_t)$ for some measurable function $u$ and that $\mathrm{e}^{-rt}A_t$ is a $\Q$-martingale with $A_T=g(E_T)$.
Fix a time $t\in[0,T)$ and set $Y=\mathrm{e}^{-r(T-t)}g(E_T)$.
Then, for every bounded measurable function $v\colon[0,T]\times\R^n\to\R$,
\begin{equation}\label{eq:biasvariance}
  \E^{\Q}\bigl[ \bigl( v(t,X_t)-Y \bigr)^2 \bigr]
  = \E^{\Q}\bigl[ \bigl( v(t,X_t)-u(t,X_t) \bigr)^2 \bigr]
   + \E^{\Q}\bigl[ \operatorname{Var}^{\Q} \bigl( Y\,\big|\,X_t \bigr) \bigr].
\end{equation}
In particular, if the data in~\eqref{eq:loss_pc} are generated from exactly coupled paths with targets~(b), then the expected loss $\E^{\Q}[\Loss_{\mathrm{PC}}(\theta)]$ equals the mean squared error of $u_\theta$ with respect to $u$ at the sampling times plus a constant that does not depend on $\theta$.
Therefore, the minimizers of the expected loss over all bounded measurable functions coincide with $u$, almost everywhere with respect to the law of $X_{t_k}$, $k\in\mathcal{K}$.
\end{proposition}

\begin{proof}
Using~\eqref{eq:price} and the assumption $A_t=u(t,X_t)$, we have that $u(t,X_t)=\E^{\Q}[Y\,|\,\mathcal{F}_t]$.
Since $u(t,X_t)$ is $\sigma(X_t)$-measurable and $\sigma(X_t)\subset\mathcal{F}_t$, the tower property yields $u(t,X_t)=\E^{\Q}[Y\,|\,X_t]$.
Note that $Y$ is bounded by $\Pi$, so all moments exist.
Writing
\begin{equation*}
    v(t,X_t)-Y = \bigl(v(t,X_t)-u(t,X_t)\bigr) + \bigl(u(t,X_t)-Y\bigr)
\end{equation*}
and expanding the square yields the cross term
\begin{equation*}
\begin{split}
&\E^{\Q}\Bigl[ \bigl( v(t,X_t)-u(t,X_t) \bigr) \bigl( u(t,X_t)-Y \bigr) \Bigr]\\
&\qquad= \E^{\Q}\Bigl[ \bigl( v(t,X_t)-u(t,X_t) \bigr)\,
  \E^{\Q}\bigl[ u(t,X_t)-Y\,\big|\,X_t \bigr] \Bigr] = 0.
\end{split}
\end{equation*}
The last term satisfies
\begin{equation*}
    \E^{\Q} \bigl[ (u(t,X_t)-Y)^2 \bigr]
     =\E^{\Q} \bigl[ \operatorname{Var}^{\Q}(Y\,|\,X_t) \bigr],
\end{equation*}
which proves~\eqref{eq:biasvariance}.
The statement about $\Loss_{\mathrm{PC}}$ follows by applying~\eqref{eq:biasvariance} with $v=u_\theta$ to each summand in~\eqref{eq:loss_pc} and using the linearity of the expectation. \qed
\end{proof}

Proposition~\ref{prop:pc} justifies using a small number of noisy Monte Carlo samples because
the noise only contributes a constant term to the expected loss that is independent of the parameters $\theta$ and does not shift its minimizer.
The variance term only affects the fluctuation of the empirical loss around its expectation, which decreases as the number of samples $M|\mathcal{K}|$ increases.

In practice, however, two sources of error remain.
First, the paths are gene\-ra\-ted using the approximate coupling $\widehat{A}$ instead of the exact price, which introduces a bias in the data.
Second, near the cap the singular behavior described in Remark~\ref{rem:singular} makes the discretized indicator function $g(\widehat{E}_N)$ sensitive to the time discretization.
Both errors are reduced by the alternating scheme of Section~\ref{sec:algorithm}, in which the deep FBSDE solver and the PINN are repeatedly made consistent with each other.
For linear problems, a complete non-asymptotic error analysis of PINNs with Feynman--Kac supervision is provided in~\cite{Tepakbong26}, based on a decomposition of the excess risk into approximation, statistical, and optimization errors.
Extending this analysis to the coupled setting considered here remains an open question.

The \emph{total loss} of the PINN is
\begin{equation}\label{eq:loss_total}
\Loss(\theta) = \Loss_{\mathrm{PDE}}(\theta)
+ \lambda_{\mathrm{TC}}\,\Loss_{\mathrm{TC}}(\theta)
+ \lambda_{\mathrm{BC}}\,\Loss_{\mathrm{BC}}(\theta)
+ \lambda_{\mathrm{PC}}\,\Loss_{\mathrm{PC}}(\theta),
\end{equation}
with positive weights $\lambda_{\mathrm{TC}}$, $\lambda_{\mathrm{BC}}$, and $\lambda_{\mathrm{PC}}$.
The probabilistic consistency term does not replace the PDE constraint; rather, it regularizes the optimization process.
We expect it to help in three ways.
First, it provides absolute function values in the interior of the domain, which anchors the network and reduces the set of approximations with small residual.
%%%%%%%%%%%%
For linear PDEs, Tepakbong et al.~\cite{Tepakbong26} have quantified this effect, demonstrating that pointwise supervision improves the conditioning of the PINN loss, regardless of how the labels are obtained.
%%%
Second, anchor values near discontinuities carry information about steep fronts directly, so that this information does not have to be propagated from the terminal condition through the residual alone.
%%%
Third, oscillations of $u_\theta$ between anchor points increase $\Loss_{\mathrm{PC}}$, which counteracts over- and undershooting.
The first effect is visible in the numerical experiments of Section~\ref{sec:numerics}, where the supervision reduces the PINN error along the trajectories.
The second and third effects concern the discontinuous terminal condition and are not tested by the smooth benchmarks considered there.

In computational finance, Monte Carlo pricing engines are often readily available, eliminating the need for additional data acquisition.
If market data are available, a data misfit term can be added to~\eqref{eq:loss_total}.
The probabilistic consistency term will then still serve as a model-based regularization.

\subsection{Collocation Points and Loss Weights}\label{sec:collocation}
The interior collocation points are drawn from a mixture of the uniform distribution on $[0,T)\times\mathcal{D}$ and a distribution concentrated near the discontinuity, that is, near $t=T$ and $E=\Ecap$.
To prevent overfitting to a fixed set of points, the collocation points are redrawn every $N_{\mathrm{redraw}}$ iterations.
The loss weights are fixed during training.
Since the terminal condition determines the solution and is otherwise underrepresented, we set the terminal condition weight $\lambda_{\mathrm{TC}}$ to be about one order of magnitude larger than the remaining weights.

\subsection{The Alternating FBSDE--PINN Algorithm}\label{sec:algorithm}
Algorithm~\ref{alg:afpa} summarizes the proposed method.
After the initial training phase of the deep FBSDE solver, the following three steps are repeated:
generation of Monte Carlo data by the deep FBSDE solver, training of the PINN with loss~\eqref{eq:loss_total}, and training of the deep FBSDE solver with loss~\eqref{eq:loss_fb}, which contains the current PINN.
Neither network is reinitialized.
Each phase begins with the parameters from the previous phase.
This drives the two networks, which approximate the same solution by different methods, toward each other.
The aim is for the weaknesses of one approach to be compensated by the other.
The algorithm terminates with a PINN training phase.

\begin{algorithm}[htb]
\caption{Alternating FBSDE--PINN Algorithm (AFPA)}\label{alg:afpa}
\begin{algorithmic}[1]
\Require model coefficients, payoff $g$, weights
  $\lambda_{\mathrm{TC}}$, $\lambda_{\mathrm{BC}}$, $\lambda_{\mathrm{PC}}$,
  $\lambda_{\mathrm{C}}$, number of outer iterations $K$
\Ensure PINN approximation $u_\theta$ of the pricing function
\State Initialize the networks $u_\theta$ and $(\widehat{A}_0,Z_\eta)$
\State Train $\eta$ by minimizing $\Loss_{\mathrm{FB}}^{(0)}$
  in~\eqref{eq:loss_fb0}
  \Comment{initial FBSDE phase}
\For{$\ell=1,\ldots,K$}
  \State Simulate $M$ paths by~\eqref{eq:euler} and build the data
    set $\mathcal{S}^{(\ell)}$
    \Comment{Monte Carlo data}
  \State Train $\theta$ by minimizing $\Loss$ in~\eqref{eq:loss_total}
    with $\mathcal{S}=\mathcal{S}^{(\ell)}$
    \Comment{PINN phase}
  \If{$\ell<K$}
    \State Train $\eta$ by minimizing
      $\Loss_{\mathrm{FB}}(\,\cdot\,;\theta)$ in~\eqref{eq:loss_fb}
      \Comment{coupled FBSDE phase}
  \EndIf
\EndFor
\State \Return $u_\theta$
\end{algorithmic}
\end{algorithm}

Each training phase stops after a predetermined number of iterations or when the specified loss level is reached.
The outer loop stops after $K$ iterations or when the two networks converge within a specified tolerance.
The method involves a considerable number of hyperparameters, including the architectures, learning rates, and numbers of iterations of both networks, the time step and number of paths of the Euler--Maruyama scheme, the resampling frequencies, the loss weights, and the number of outer iterations, see Table~\ref{tab:parameters}.
Poor balance between the phases wastes computational effort on one network while the other remains undertrained.

Let us briefly comment on the practical relevance of the proposed method.
The two networks serve complementary purposes.
The deep FBSDE solver provides the current price $\widehat{A}_0$, and the PINN provides
the pricing function $u_\theta$ on the whole domain, as required for scenario analyses
and stress tests without retraining.
The process $Z$, given along the paths by $Z_\eta$ and everywhere in $\mathcal{D}$ by
$\sigma^\top\nabla_x u_\theta$, yields hedge ratios with respect to the traded fuels.
The method thus provides the price, the pricing function, and the hedge ratios within a
single training run.
In a complete market, where every source of risk is traded, $Z$ would moreover define a
replicating strategy, so that the same training would also yield the hedging portfolio
of the claim.
In the framework of carbon allowances, the market is not complete, since electricity
demand is not traded.
Therefore, the allowance cannot be replicated: the fuel components of $Z$ only allow a
partial hedge, and the remaining demand risk has to be managed by other means.
Moreover, the risk-neutral measure $\Q$ is not unique in this case, so the
price depends on the choice of $\Q$ made in the model.

\begin{table}[htbp]
\centering
\caption{Hyperparameters of AFPA and their notation.}
\label{tab:parameters}
\begin{tabular}{@{}lp{0.62\textwidth}@{}}
\toprule
Notation & Meaning \\
\midrule
$K$ & Number of outer iterations of Algorithm~\ref{alg:afpa} \\
$n_{\mathrm{FB}}$, $n_{\mathrm{PINN}}$ & Maximum number of iterations per training phase of the deep FBSDE solver and of the PINN \\
$\alpha_{\mathrm{FB}}$, $\alpha_{\mathrm{PINN}}$ & Learning rates of the optimizers of the deep FBSDE solver and of the PINN \\
$J$ & Number of paths per training batch of the deep FBSDE solver \\
$M$ & Number of Monte Carlo paths in the data set $\mathcal{S}$ for the PINN \\
$N_{\mathrm{r}}$, $N_{\mathrm{T}}$, $N_{\mathrm{b}}$ & Numbers of interior, terminal, and boundary collocation points per PINN batch \\
$N$ & Number of time steps of the Euler--Maruyama scheme (training and Monte Carlo simulation may use different values) \\
$\lambda_{\mathrm{PC}}$ & Weight of the Monte Carlo supervision of the PINN in~\eqref{eq:loss_total} \\
$\lambda_{\mathrm{C}}$ & Weight of the PINN feedback on the deep FBSDE solver in~\eqref{eq:loss_fb} \\
$\lambda_{\mathrm{TC}}$, $\lambda_{\mathrm{BC}}$ & Weights of the terminal and boundary losses in~\eqref{eq:loss_total} \\
$L$, $n_0$, \dots & Architecture of each network: number of hidden layers, neurons per layer, activation function \\
\bottomrule
\end{tabular}
\end{table}

\section{Numerical Experiments}\label{sec:numerics}

\subsection{Benchmark Problems and Error Measures}\label{sec:setup}
To assess the coupling mechanism of AFPA against exact solutions, we consider fully coupled FBSDEs of the general form
\begin{equation}\label{eq:fbsde_general}
\begin{aligned}
  \diff X_t&=b(t,X_t,Y_t,Z_t)\,\diff t+\sigma(t,X_t,Y_t,Z_t)\,\diff W_t, && X_0=x_0,\\
  \diff Y_t&=-f(t,X_t,Y_t,Z_t)\,\diff t+Z_t^\top \diff W_t, && Y_T=g(X_T),
\end{aligned}
\end{equation}
with $X_t\in\R^d$, a $d$-dimensional Brownian motion $W$, and a diagonal diffusion matrix~$\sigma$, for which the solution $Y_t=u(t,X_t)$ is known explicitly.
The structural model~\eqref{eq:fbsde} is a special case with $f(t,x,y,z)=-ry$ and a degenerate diffusion.
Accordingly, the residual~\eqref{eq:residual} is replaced by
\begin{equation*}
  \mathcal{R}[u_\theta]=\partial_t u_\theta+\sum_{i=1}^d b_i\,\partial_{x_i}u_\theta
  +\frac12\sum_{i=1}^d \sigma_{ii}^2\,\partial_{x_ix_i}u_\theta+f(t,x,u_\theta,z),
  \qquad z_i=\sigma_{ii}\,\partial_{x_i}u_\theta,
\end{equation*}
with the coefficients evaluated at $(t,x,u_\theta,z)$, and the drift $r\widehat{A}_k$ in the Euler--Maruyama scheme~\eqref{eq:euler} is replaced by $-f$.
In these experiments, the network $Z_\eta$ receives the current value of $Y$ as an additional input, $Z_\eta(t,x,y)$, and $Y_0^\eta$ denotes the trainable initial value of the deep FBSDE solver (denoted by $\widehat{A}_0$ in Section~\ref{sec:fbsde}).
The boundary loss $\Loss_{\mathrm{BC}}$ is specific to the emission cap and is not used here.
Since the terminal conditions of these benchmarks are smooth, they test the coupling between the two networks rather than the treatment of the discontinuity.
The hyperparameters of AFPA are summarized in Table~\ref{tab:parameters}.

Let $u$ be the exact solution and $Z^*$ the exact control, so that $Z_t=Z^*(t,X_t)$ with
\begin{equation*}
  Z^*_i(t,x)=\sigma_{ii}\bigl(t,x,u(t,x),Z^*(t,x)\bigr)\,\partial_{x_i}u(t,x),
  \qquad i=1,\dots,d.
\end{equation*}
All trained models are evaluated on two fixed test sets.
These sets are drawn once, with a fixed seed independent of training:
\begin{enumerate}
  \item[(i)] the global set $\mathcal G$ of $5\cdot 10^4$ points drawn uniformly on
    $[0,T]\times[-1,4]^d$;
  \item[(ii)] the tube $\mathcal T=\{(t_n,X^{(j)}_n)\}$, built from $2000$
    Euler paths of the exact forward dynamics with step size $\delta=T/100$ and $t_n=n\delta$,
    \begin{equation*}
      X^{(j)}_{n+1}=X^{(j)}_n
      +b\bigl(t_n,X^{(j)}_n,u_n^{(j)},Z_n^{(j)}\bigr)\,\delta
      +\sigma\bigl(t_n,X^{(j)}_n,u_n^{(j)},Z_n^{(j)}\bigr)\,\Delta W^{(j)}_n,
    \end{equation*}
    where $u_n^{(j)}=u(t_n,X^{(j)}_n)$, $Z_n^{(j)}=Z^*(t_n,X^{(j)}_n)$, $X^{(j)}_0=x_0$, and $n=0,\dots,99$.
\end{enumerate}
For $\mathcal V\in\{\mathcal G,\mathcal T\}$, we report the relative error
of the PINN,
\begin{equation}\label{eq:err-u}
  E_{\mathcal V}
  =\left(
    \frac{\sum_{(t,x)\in\mathcal V}\bigl(u_\theta(t,x)-u(t,x)\bigr)^2}
         {\sum_{(t,x)\in\mathcal V}u(t,x)^2}
  \right)^{1/2},
\end{equation}
and the relative error of the control network on the tube,
\begin{equation}\label{eq:err-z}
  E_Z
  =\left(
    \frac{\sum_{(t,x)\in\mathcal T}
          \bigl\lVert Z_\eta\bigl(t,x,u(t,x)\bigr)-Z^*(t,x)\bigr\rVert^2}
         {\sum_{(t,x)\in\mathcal T}\lVert Z^*(t,x)\rVert^2}
  \right)^{1/2}.
\end{equation}
We also report the relative errors $\lvert Y_0^\eta-Y_0\rvert/Y_0$ and
$\lvert u_\theta(0,x_0)-Y_0\rvert/Y_0$ at the initial state, where $Y_0=u(0,x_0)$, and the signed error $(Y_0^\eta-Y_0)/Y_0$.
The quantities~\eqref{eq:err-u} are Monte Carlo approximations of relative $L^2$ errors,
with respect to the uniform measure on the domain and to the law of the solution
process, respectively.
In \eqref{eq:err-z}, the network $Z_\eta$ receives the exact value $y=u(t,x)$
as input.
Hence, $E_Z$ measures the error of the control network alone,
independently of any error in $Y$.

\subsection{Example 1}\label{sec:ex1}
We first consider the FBSDE~\eqref{eq:fbsde_general} from Ji et al.~\cite[Example~2]{Ji20},
who adopt it from Fu, Zhao, and Zhou~\cite{Fu2017}, in which $b$ and $\sigma$ depend on $Y$ but not on $Z$.
The coefficients are
\begin{equation*}
  b_i(t,x,y)=\tfrac t2\cos^2(y+x_i),
  \qquad
  \sigma_{ii}(t,x,y)=\tfrac t2\sin^2(y+x_i),
  \qquad
  i=1,\dots,d,
\end{equation*}
\begin{equation*}
  g(x)=\frac1d\Bigl[\sum_{i=1}^{d-1} x_i^2\,(x_{i+1}+T)+x_d^2\,(x_1+T)\Bigr],
\end{equation*}
\begin{multline*}
  f(t,x,y,z)=\sum_{i=1}^d z_i
  -\frac1d\Bigl(1+\frac t2\Bigr)\sum_{i=1}^d x_i^2
  -\frac td\Bigl[\sum_{i=1}^{d-1} x_i\,(x_{i+1}+t)+x_d\,(x_1+t)\Bigr]\\
  -\frac{t^2}{4d}\Bigl[\sum_{i=1}^{d-1} (x_{i+1}+t)\sin^4(y+x_i)
  +(x_1+t)\sin^4(y+x_d)\Bigr].
\end{multline*}
The exact solution is $Y_t=u(t,X_t)$ with
\begin{equation*}
  u(t,x)=\frac1d\Bigl[\sum_{i=1}^{d-1} x_i^2\,(x_{i+1}+t)+x_d^2\,(x_1+t)\Bigr].
\end{equation*}
As in Ji et al.~\cite{Ji20}, we take $d=5$, $x_0=(1,\dots,1)$, $T=0.5$, and $N=25$ time steps.
The value to be approximated is then $Y_0=u(0,x_0)=1$.%
\footnote{Ji et al.\ print the coefficient $t^2/(2d^2)$ for the last term of $f$,
which coincides with $t^2/(4d)$ only for $d=2$; with $t^2/(4d)$, $u$ solves the
associated PDE in any dimension.}

Each run uses $1800$ iterations of the deep FBSDE solver and $3000$ iterations of the PINN in total.
We vary the weight $\lambda_{\mathrm{PC}}$ of the Monte Carlo supervision of the PINN by the
FBSDE solver, and the weight $\lambda_{\mathrm{C}}$ of the feedback of the PINN on the
FBSDE solver.
Each configuration is run with ten seeds, and configurations are compared seed by
seed.
By construction, with $\lambda_{\mathrm{PC}}=0$ the PINN does not depend on the FBSDE solver,
and with $\lambda_{\mathrm{C}}=0$ the FBSDE solver does not depend on the PINN.
Since all runs with the same seed use identical random draws, the PINN results coincide for all runs with $\lambda_{\mathrm{PC}}=0$, and the FBSDE results coincide for all runs with $\lambda_{\mathrm{C}}=0$; we verified this bitwise equality on all ten seeds.

\begin{table}[ht]
\centering
\caption{Errors on Example~1 ($d=5$, $T=0.5$, $N=25$),
mean $\pm$ standard deviation over 10 seeds, in \,\%; for the signed error, only the mean is given.}
\label{tab:ablation}
\resizebox{\textwidth}{!}{%
\begin{tabular}{@{}cc ccc ccc@{}}
\toprule
 & & \multicolumn{3}{c}{FBSDE solver} & \multicolumn{3}{c}{PINN} \\
\cmidrule(lr){3-5}\cmidrule(l){6-8}
$\lambda_{\mathrm{PC}}$ & $\lambda_{\mathrm{C}}$
  & $\lvert Y_0^\eta-1\rvert$ & $Y_0^\eta-1$ & $E_Z$
  & $\lvert u_\theta(0,x_0)-1\rvert$ & $E_{\mathcal T}$ & $E_{\mathcal G}$ \\
\midrule
$0$   & $0$    & $0.32\pm0.12$ & $-0.32$ & $16.7\pm0.6$
  & $5.49\pm2.79$ & $4.38\pm2.47$ & $2.16\pm0.25$ \\
$0$   & $0.05$ & $1.11\pm0.56$ & $+0.60$ & $18.4\pm1.3$
  & $5.49\pm2.79$ & $4.38\pm2.47$ & $2.16\pm0.25$ \\
$0$   & $0.1$  & $1.87\pm0.90$ & $+1.11$ & $20.0\pm2.1$
  & $5.49\pm2.79$ & $4.38\pm2.47$ & $2.16\pm0.25$ \\
$0$   & $0.2$  & $2.66\pm1.26$ & $+1.72$ & $25.7\pm8.7$
  & $5.49\pm2.79$ & $4.38\pm2.47$ & $2.16\pm0.25$ \\
\midrule
$0.2$ & $0$    & $0.32\pm0.12$ & $-0.32$ & $16.7\pm0.6$
  & $1.16\pm0.67$ & $0.84\pm0.25$ & $2.33\pm0.36$ \\
$0.2$ & $0.05$ & $0.61\pm0.55$ & $-0.56$ & $17.8\pm1.5$
  & $1.72\pm1.22$ & $1.11\pm0.59$ & $2.35\pm0.34$ \\
$0.2$ & $0.1$  & $0.70\pm0.39$ & $-0.53$ & $17.9\pm1.3$
  & $1.55\pm1.26$ & $1.11\pm0.63$ & $2.32\pm0.35$ \\
$0.2$ & $0.2$  & $1.25\pm0.99$ & $-0.91$ & $20.9\pm6.3$
  & $1.99\pm1.53$ & $1.13\pm0.61$ & $2.33\pm0.32$ \\
\bottomrule
\end{tabular}}
\end{table}

The supervision improves the PINN along the trajectories:
with $\lambda_{\mathrm{C}}=0$, it reduces the error at $x_0$ from $5.49\,\%$ to $1.16\,\%$
and the error in the tube from $4.38\,\%$ to $0.84\,\%$ (on 9 of the 10 seeds),
while the global error increases slightly, from $2.16\,\%$ to $2.33\,\%$.
Conversely, no value of $\lambda_{\mathrm{C}}$ improves on $\lambda_{\mathrm{C}}=0$:
with $\lambda_{\mathrm{PC}}=0$, every value increases the error on $Y_0$ on all ten seeds,
and $Y_0^\eta$ moves toward the value of the PINN.
This is consistent with the accuracy of the two components at $x_0$:
the FBSDE solver, which optimizes the single value $Y_0$, is more accurate there than
the PINN, which approximates the whole surface.
Supervising the less accurate component improves it,
whereas pulling the more accurate one toward the less accurate one degrades it.

\subsection{Example 2}\label{sec:ex2}
We also consider the one-dimensional FBSDE of Ji et al.~\cite[Example~3]{Ji20},
in which  % both 
the drift and the diffusion of the forward equation depend on $Y$
and $Z$:
\begin{equation*}
  b(t,x,y,z)=-\tfrac12\sin(t+x)\cos(t+x)\,(y^2+z),
\end{equation*}
\begin{equation*}
  \sigma(t,x,y,z)=\tfrac12\cos(t+x)\,\bigl(y\sin(t+x)+z+1\bigr),
\end{equation*}
\begin{equation*}
  f(t,x,y,z)=yz-\cos(t+x),
  \qquad
  g(x)=\sin(T+x).
\end{equation*}
The exact solution is $Y_t=\sin(t+X_t)$, $Z_t=\cos^2(t+X_t)$.
As in~\cite{Ji20}, we take $d=1$, $x_0=1$, $T=0.1$ and $N=25$, so that $Y_0=\sin 1\approx 0.84147$.
Since $\sigma$ depends on $z$, the relation $z=\sigma(t,x,u,z)\,\partial_x u$ used in the PDE residual is implicit in $z$; being affine in $z$, it is solved explicitly.
Each run uses $600$ iterations of the FBSDE solver and $900$ iterations of the PINN in total.
The test sets are built as for Example~1, with $d=1$.

\begin{table}[ht]
\centering
\caption{Errors on Example~2 ($d=1$, $T=0.1$, $N=25$),
mean $\pm$ standard deviation over 10 seeds, in \%; for the signed error, only the mean is given.}
\label{tab:ablation-ex3}
\resizebox{\textwidth}{!}{%
\begin{tabular}{@{}cc ccc ccc@{}}
\toprule
 & & \multicolumn{3}{c}{FBSDE solver} & \multicolumn{3}{c}{PINN} \\
\cmidrule(lr){3-5}\cmidrule(l){6-8}
$\lambda_{\mathrm{PC}}$ & $\lambda_{\mathrm{C}}$
  & $\frac{\lvert Y_0^\eta-Y_0\rvert}{Y_0}$ & $\frac{Y_0^\eta-Y_0}{Y_0}$ & $E_Z$
  & $\frac{\lvert u_\theta(0,x_0)-Y_0\rvert}{Y_0}$ & $E_{\mathcal T}$ & $E_{\mathcal G}$ \\
\midrule
$0$   & $0$   & $0.030\pm0.019$ & $-0.027$ & $3.47\pm0.83$
  & $0.71\pm0.39$ & $0.63\pm0.38$ & $1.20\pm0.22$ \\
$0$   & $0.1$ & $0.099\pm0.065$ & $+0.099$ & $3.17\pm0.82$
  & $0.71\pm0.39$ & $0.63\pm0.38$ & $1.20\pm0.22$ \\
\midrule
$0.2$ & $0$   & $0.030\pm0.019$ & $-0.027$ & $3.47\pm0.83$
  & $0.29\pm0.18$ & $0.27\pm0.14$ & $1.24\pm0.17$ \\
$0.2$ & $0.1$ & $0.045\pm0.029$ & $+0.044$ & $3.22\pm0.83$
  & $0.34\pm0.17$ & $0.30\pm0.15$ & $1.33\pm0.19$ \\
\bottomrule
\end{tabular}}
\end{table}

The conclusions of Example~1 carry over to Example~2.
The supervision improves the PINN along the trajectories:
with $\lambda_{\mathrm{C}}=0$, it reduces the relative error at $x_0$ from $0.71\,\%$ to
$0.29\,\%$ and the error in the tube from $0.63\,\%$ to $0.27\,\%$, on all ten seeds,
while the global error is almost unchanged ($1.20\,\%$ against $1.24\,\%$).
The feedback again degrades $Y_0$:
with $\lambda_{\mathrm{PC}}=0$, it increases the error on $Y_0$ from $0.030\,\%$ to $0.099\,\%$
(on 9 of the 10 seeds).
The mechanism is the same as in Example~1.
The PINN overestimates the solution at $x_0$ on every seed ($+0.71\,\%$ on average without supervision, $+0.29\,\%$ with it),
and the feedback moves $Y_0^\eta$ from below the exact value ($-0.027\,\%$) to above it ($+0.099\,\%$ and $+0.044\,\%$).
On both examples, the FBSDE solver is more accurate than the PINN at $x_0$, and pulling it toward the PINN degrades $Y_0$.
Unlike in Example~1, the feedback slightly improves the control network:
$E_Z$ decreases from $3.47\,\%$ to $3.17\,\%$ (on 9 of the 10 seeds).
A plausible explanation is that, in dimension one, the PINN learns the solution surface accurately enough for its gradient to provide a useful target for $Z$.

Let us briefly compare our results with those of Ji et al.~\cite{Ji20}, who report the relative error of the mean of $Y_0$ over ten runs.
For their Algorithms~1 and~3, it is $4.32\cdot10^{-3}$ and $4.24\cdot10^{-4}$,
with variances of $Y_0$ of $1.26\cdot10^{-5}$ and $5.74\cdot10^{-8}$, after $2589$ and $2030$ iterations on average~\cite{Ji20}.
Without feedback, our method reaches a relative error of the mean of $2.65\cdot10^{-4}$, with a variance of $3.93\cdot10^{-8}$, after $600$ iterations of the FBSDE solver.
With the full coupling, these values are $4.40\cdot10^{-4}$ and $6.46\cdot10^{-8}$.
Running times are not compared, since the hardware differs and our runs also train the PINN.

%%%%%%%%%%%%%%%%%%%%%
\subsection{Example 2 with a Coarse Time Grid}\label{sec:ex2coarse}
In Examples~1 and~2, the FBSDE solver is more accurate than the PINN at $x_0$, the supervision helps, and the feedback degrades $Y_0$.
To test whether this ordering explains the behavior of the two couplings, we consider a regime in which the FBSDE solver is the less accurate component.
We keep the equation of Example~2 and take $T=0.5$ and $N=10$.
%The domain of the PINN 
The PINN domain is enlarged to $[-2.5,4.5]$ to contain the trajectories; all other settings are unchanged.

\begin{table}[ht]
\centering
\caption{Errors on Example~2 with a coarse time grid ($d=1$, $T=0.5$, $N=10$),
mean $\pm$ standard deviation over 10 seeds, in \,\%; for the signed error, only the mean is given.}
\label{tab:ablation-ex3-coarse}
\resizebox{\textwidth}{!}{%
\begin{tabular}{@{}cc ccc ccc@{}}
\toprule
 & & \multicolumn{3}{c}{FBSDE solver} & \multicolumn{3}{c}{PINN} \\
\cmidrule(lr){3-5}\cmidrule(l){6-8}
$\lambda_{\mathrm{PC}}$ & $\lambda_{\mathrm{C}}$
  & $\frac{\lvert Y_0^\eta-Y_0\rvert}{Y_0}$ & $\frac{Y_0^\eta-Y_0}{Y_0}$ & $E_Z$
  & $\frac{\lvert u_\theta(0,x_0)-Y_0\rvert}{Y_0}$ & $E_{\mathcal T}$ & $E_{\mathcal G}$ \\
\midrule
$0$   & $0$    & $1.91\pm0.25$ & $-1.91$ & $14.9\pm1.7$
  & $0.62\pm0.34$ & $0.49\pm0.21$ & $1.66\pm0.31$ \\
$0$   & $0.05$ & $1.80\pm0.32$ & $-1.80$ & $14.6\pm2.1$
  & $0.62\pm0.34$ & $0.49\pm0.21$ & $1.66\pm0.31$ \\
$0$   & $0.1$  & $1.57\pm0.19$ & $-1.57$ & $13.7\pm1.4$
  & $0.62\pm0.34$ & $0.49\pm0.21$ & $1.66\pm0.31$ \\
$0$   & $0.2$  & $1.37\pm0.24$ & $-1.37$ & $12.9\pm1.1$
  & $0.62\pm0.34$ & $0.49\pm0.21$ & $1.66\pm0.31$ \\
\midrule
$0.2$ & $0$    & $1.91\pm0.25$ & $-1.91$ & $14.9\pm1.7$
  & $0.51\pm0.29$ & $0.55\pm0.25$ & $1.84\pm0.26$ \\
$0.2$ & $0.05$ & $1.85\pm0.21$ & $-1.85$ & $14.4\pm1.8$
  & $0.52\pm0.35$ & $0.60\pm0.21$ & $1.80\pm0.26$ \\
$0.2$ & $0.1$  & $1.79\pm0.25$ & $-1.79$ & $14.5\pm1.5$
  & $0.49\pm0.29$ & $0.54\pm0.18$ & $1.78\pm0.27$ \\
$0.2$ & $0.2$  & $1.70\pm0.24$ & $-1.70$ & $13.7\pm1.1$
  & $0.42\pm0.27$ & $0.53\pm0.20$ & $1.78\pm0.16$ \\
\bottomrule
\end{tabular}}
\end{table}

With the coarse time grid, the ordering is reversed:
the PINN alone is more accurate than the FBSDE solver at $x_0$ ($0.62\,\%$ against $1.91\,\%$, on all ten seeds), and the behavior of the two couplings is reversed as well.
The feedback now improves the FBSDE solver, and the improvement grows with $\lambda_{\mathrm{C}}$: the error on $Y_0$ decreases from $1.91\,\%$ to $1.80\,\%$, $1.57\,\%$ and $1.37\,\%$ for $\lambda_{\mathrm{C}}=0.05$, $0.1$ and $0.2$, and $E_Z$ from $14.9\,\%$ to $12.9\,\%$.
For $\lambda_{\mathrm{C}}=0.1$ and $0.2$, both errors decrease on all ten seeds.
The FBSDE solver underestimates $Y_0$ and the PINN overestimates it
($+0.62\,\%$ on average), so the feedback moves $Y_0^\eta$ toward the more accurate
estimate.
Conversely, the supervision no longer improves the PINN: its error at $x_0$ decreases on only 5 of the 10 seeds and its error in the tube on 3 of them, while the global error increases on all ten seeds.
The supervised PINN inherits the bias of the FBSDE solver: its signed error at $x_0$ changes from $+0.62\,\%$ to $-0.44\,\%$.
Nevertheless, the supervised PINN remains more accurate than the FBSDE solver at $x_0$ ($0.42\,\%$ to $0.52\,\%$), and with the full coupling the feedback still improves $Y_0$, increasingly with $\lambda_{\mathrm{C}}$: the error decreases from $1.91\,\%$ to $1.85\,\%$, $1.79\,\%$ and $1.70\,\%$.
However, the improvement is smaller than with the feedback alone, on at least 9 of the 10 seeds for each value of $\lambda_{\mathrm{C}}$:
the supervision has already pulled the PINN toward the FBSDE solver, so the feedback transmits a smaller correction.

The three experiments are consistent with a simple rule: each coupling improves the receiving component when the emitting component is the more accurate one near $x_0$, but may degrade it otherwise.
When the FBSDE solver is the more accurate component (Examples~1 and~2), the supervision improves the PINN and the feedback degrades $Y_0$. 
When the time discretization makes the FBSDE solver the less accurate component, the roles are reversed.
In both cases, the coupling transmits the bias of the emitting component, as shown by the sign of the errors.
This suggests that the choice of the coupling weights can be guided by an estimate of the accuracy of each component, for instance of the time discretization error of the FBSDE solver.

%%%%%%%%%%%%%%%%%%%%
\section{Conclusions}\label{sec:conclusion}
We have proposed the AFPA method for the nonlinear pricing PDEs of structural carbon market models.
The method couples a physics-informed neural network, which enforces the local differential form of the pricing equation, with a deep FBSDE solver, which provides Monte Carlo estimates based on the probabilistic representation of the same problem.
The Monte Carlo estimates enter the PINN as a probabilistic consistency regularization, which, for exactly coupled paths, does not bias the minimizer of the expected loss.
The method is completed by collocation points concentrated near the terminal discontinuity and by an exact boundary condition at the emission cap.

Numerical experiments on fully coupled benchmark FBSDEs with known solutions clarify the role of the two coupling directions.
When the deep FBSDE solver is the more accurate component, the Monte Carlo supervision reduces the PINN error at the initial state and along the trajectories by a factor of up to five, while the global error remains almost unchanged.
When a coarse time discretization makes the deep FBSDE solver the less accurate component, the feedback of the PINN on the solver improves both the initial value and the control.
In all cases, each coupling transmits the bias of the emitting network, so the coupling weights should be chosen according to the expected accuracy of the two components, for instance, on the basis of an estimate of the time discretization error of the deep FBSDE solver.

Several extensions are of interest.
The next step is the application of AFPA to calibrated structural models of the EU ETS with several fuels, where the discontinuous terminal condition and the degenerate emission dynamics come fully into play.
Jumps in demand and fuel prices lead to partial integro-differential equations, for which deep solvers for BSDEs with jumps are available.
Multi-period models with banking, borrowing, and the Market Stability Reserve increase the dimension and the complexity of the coupling.
On the methodological side, adaptive loss weights, adaptive choices of the coupling weights, and residual-based sampling could replace the fixed choices used here.
% Moreover, 
The preconditioning and error analysis of Feynman--Kac supervised PINNs~\cite{Tepakbong26} could be extended from linear PDEs to the coupled problem considered here.

Finally, in our experiments, enriching the PINN input with Fourier feature embeddings~\cite{Tancik20,Wang21} did not improve the accuracy, although such embeddings are designed to counteract the spectral bias that affects problems with nonsmooth terminal data.
A systematic investigation of Fourier features for the pricing PDE with its discontinuous terminal condition, for instance with multiscale or trainable frequencies~\cite{Wang21} or reparameterized architectures~\cite{YWang26}, and in combination with the concentrated collocation points, is left for future work.

%%%%%%%%%%%%%%%%%%%%%%%%%%%%%%
\section*{Declarations}

\paragraph{Funding}
Both authors acknowledge funding by the Deutsche Forschungsgemeinschaft (DFG, German Research Foundation) within the bilateral German--Spanish project APMANA-EAREC, Project-ID 541395546.

\paragraph{Competing interests}
The authors declare that they have no competing interests.

\paragraph{Availability of data and materials}
The code used in this study is available from the corresponding author on reasonable request.

\paragraph{Authors' contributions}
All authors contributed equally to this work.

\end{document}